\documentclass[amsmath,amssymb,twocolumn,amsfonts,longbibliography]{revtex4-2}
\usepackage{graphicx}
\usepackage{epsfig}
\usepackage{bm}
\usepackage{bbm,mathbbol}
\usepackage{braket,bigints}
\usepackage{amsthm}
\usepackage{physics}
\usepackage{siunitx}
\usepackage{enumitem}
\usepackage{hyperref}
\usepackage{stmaryrd,mathtools}
\usepackage{csquotes}
\hypersetup{colorlinks=true,linkcolor=blue,citecolor=blue,urlcolor=blue}
\def \one {\mathbb{1}}
\def \beq {\begin{equation}}
\def \eeq {\end{equation}}

\def\tK{\mathbf{K}}

\def\tOmega{\bm{\mathrm{\Omega}}}
\begin{document}
\title{Probing SU($N$) Correlations through Lie-Algebraic Noise Spectroscopy}
\author{Iannis K. Kominis}
\affiliation{
School of Science, Zhejiang University of Science and Technology, Hangzhou 310023, China\\
Department of Physics, University of Crete, Heraklion 70013, Greece}
\begin{abstract}
A conserved collective observable seems blind to the interaction that conserves it. Yet in alkali vapors, spin-exchange collisions conserving the total spin shape its noise by moving spin between oppositely precessing hyperfine manifolds. We generalize this mechanism to Lie algebras, turning the noise of conserved charges into a spectrometer of interactions and correlations. For SU($N\ge3$), antisymmetric pairs produce a distinct line, absent for spin-$1/2$, whose weight reveals pair correlations and entanglement nondestructively. We propose a test in ultracold $^{173}$Yb.
\end{abstract}
\maketitle
{\it Introduction} Symmetries and conservation laws provide powerful means for investigating physical interactions. An interaction that breaks a conservation law activates otherwise forbidden dynamics, and precision measurements commonly exploit such signatures through induced polarizations, frequency shifts, or coherent responses~\cite{Budker_2007,Degen_2017}. In contrast, an interaction that conserves a collective observable cannot change it, thus its time evolution carries no trace of that interaction, neither its strength nor its effect on the constituents. This apparent blindness, however, can be lifted.

Spin-exchange collisions in alkali-metal vapors provide a familiar example. The hyperfine interaction couples the electronic and nuclear spins into two hyperfine manifolds with different total angular momentum. In a weak magnetic field, the atomic spins in the two manifolds precess in opposite directions~\cite{Happer_1972}. Each collision conserves the electronic, nuclear, and total spin of the pair but can transfer atoms between the manifolds~\cite{Happer_1972,Happer_1997}. Thus, atoms with different collision histories accumulate different precession phases. The resulting dephasing also acts on the spontaneous fluctuations of the collective spin, so that its noise spectrum carries the signature of the collisions, even in an unpolarized vapor.

Stated generally, a collective observable conserved by a strong interaction can still reveal that interaction, provided a weaker one makes the constituents evolve differently. Unlike the symmetry-breaking interactions probed in precision measurements, this perturbation is not the sought-after signal but instead works as a transducer: the noise of the conserved charges reveals the strong interaction and the correlations between the constituents. 

Here we generalize this mechanism to systems with arbitrary Lie-algebraic symmetries, an approach we term Lie-algebraic noise spectroscopy. The conserved quantities are then the collective charges, the sums over all constituents of the symmetry generators. A weak perturbation that acts differently on the constituents organizes the collective charges into noise channels. Their spectra reflect the interplay between the perturbation and the strong interaction, with relations among the channels imposed by the algebra.

Exchange interactions are a natural setting for this principle: they shuffle internal states among the constituents while conserving every collective charge, so the charges alone carry no trace of the exchange. A weak differential perturbation changes this. Under coherent exchange, the charges then fluctuate at frequencies that depend on whether a pair is symmetric or antisymmetric, so the noise spectrum sorts pairs by their exchange symmetry. For spin-$1/2$ the antisymmetric pair is the singlet, which carries no charge and stays silent. For SU($N\ge3$), antisymmetric pairs produce a line of their own. Its weight relative to its symmetric partner reveals what fraction of the pairs is antisymmetric, without calibrating the noise power, and can certify entanglement. The noise of a conserved quantity thus becomes a nondestructive witness for correlations that no single-atom observable can see. Ultracold ytterbium offers an ideal testbed: its ground and metastable clock states realize the two subsystems, their interorbital exchange is SU($N$) symmetric, and their slightly different nuclear Zeeman shifts provide the differential perturbation~\cite{Taie_2012,Scazza_2014,Cappellini_2014,Ozawa_2018,Taie_2022}. 

Finally, we return to the setting that motivated this work, exchange through random collisions as in hot vapors. Each channel then evolves from resolved precession peaks at slow exchange to a single motionally narrowed peak at fast exchange. The widths of the three SU(3) channels obey an algebraic relation independent of the exchange rate, which tests the symmetry of the collisions. Moreover, rapid exchange prolongs the lifetime of all collective coherences, extending spin-exchange-relaxation-free dynamics, the basis of the most sensitive atomic magnetometers \cite{Happer_1977,Romalis_2002,Kominis_2003}, to SU($N$).

Our approach builds on spin-noise spectroscopy, which records the spontaneous fluctuations of a collective spin without driving the system~\cite{Aleksandrov_1981,Crooker_2004,Oestreich_2005,Katsoprinakis_2007,Crooker_2010,Shah_2010,Zapasskii_2013_r,Li_2013,Glasenapp_2014,Lucivero_2016,Sinitsyn_2016,Lucivero_2017,Smirnov_2021}. It has resolved spin-exchange-shaped spectra in alkali vapors~\cite{Dellis_2014,Roy_2015,Mouloudakis_2019,Mouloudakis_2022,Mouloudakis_2023,Mouloudakis_2026}, spin coherence in cold atoms~\cite{Swar_2021}, and the nuclear-spin noise of $^{171}$Yb~\cite{Takahashi_2007}. Spin fluctuations have been proposed as probes of correlations in quantum gases and lattices~\cite{Mihaila_2006,Eckert_2007,Eckert_2008,Roscilde_2009,Bruun_2009,DeChiara_2011,Hauke_2013} and measured in two-component Fermi gases~\cite{Sanner_2011,Meineke_2012}. Quantum nondemolition and cavity techniques have squeezed collective spins in hot vapors~\cite{Kong_2020} and the nuclear spin of $^{171}$Yb~\cite{Takano_2009,Braverman_2019,PedrozoPenafiel_2020}. All these experiments address SU(2) spin or pseudospin observables. Beyond SU(2), spin-noise spectroscopy has resolved the eight single-particle SU(3) components of independent spin-one atoms~\cite{Liu_2023}, while SU($N$) interatomic correlations have been accessed at equal times through singlet--triplet oscillations~\cite{Ozawa_2018,Taie_2022}, site-resolved microscopy~\cite{GasFerrer_2026}, and, theoretically, time-of-flight noise~\cite{Mikkelsen_2023}, typically with destructive readout. The present approach is instead nondestructive and frequency resolved, and, unlike Lie-algebraic analyses of how external noise degrades symmetry-preserving dynamics~\cite{Watkins_2025}, it uses the intrinsic noise of the conserved charges as the signal.

{\it Framework} A Lie algebra consists of generators $T_a$ satisfying $[T_a,T_b]=if_{abc}T_c$, where $f_{abc}$ are the structure constants, and henceforth repeated indices are summed over. Consider several subsystems, each carrying the same generators $T_a^{(i)}$, and define the collective charges $Q_a=\sum_i T_a^{(i)}$. Suppose that a strong interaction ${\cal H}_0$ conserves these charges, $[{\cal H}_0,Q_a]=0$, but redistributes the individual contributions among the subsystems. Under ${\cal H}_0$ alone, the collective charges are constant in time and have no finite-frequency noise. If, in addition, a weak perturbation ${\cal H}_1$ breaks this conservation law, the charges evolve according to $\dot Q_a=i[{\cal H}_1,Q_a]$. Although ${\cal H}_0$ does not appear explicitly in this equation, it can still affect the dynamics of the charges. This happens when ${\cal H}_1$ acts differently on the subsystems, so that $[{\cal H}_1,Q_a]$ contains operators that ${\cal H}_0$ does not conserve. Then, ${\cal H}_0$ shapes how they evolve, and through them, how $Q_a$ evolves. In contrast, a symmetry-violating single-particle perturbation acting identically on all subsystems would only rotate the collective charges into one another, and the resulting dynamics would reveal nothing about ${\cal H}_0$. The spontaneous noise spectrum of the collective charges can thus reveal the interplay between ${\cal H}_0$ and ${\cal H}_1$. We characterize this noise by the stationary symmetrized covariance, $C_{ab}(t)=\frac{1}{2}\langle\{\delta Q_a(t),\delta Q_b(0)\}\rangle$,
where $\delta Q_a=Q_a-\langle Q_a\rangle$. Its Fourier transform results in the spectral covariance matrix $\mathsf S_Q(\omega)$, with elements $\mathsf S_{ab}(\omega)=\int_{-\infty}^{\infty}dt\,e^{i\omega t}C_{ab}(t)$.

For simplicity we focus on two subsystems, labeled $g$ and $e$, carrying the same generators, $T_a^g=T_a\otimes\one$ and $T_a^e=\one\otimes T_a$ on the pair space. Henceforth we omit the tensor-product notation. We introduce the sum and difference, $Q_a=T_a^{g}+T_a^{e}$ and $D_a=T_a^{g}-T_a^{e}$. The strong interaction conserves the charges, $[{\cal H}_0,Q_a]=0$, but redistributes their individual contributions between the subsystems, so that $[{\cal H}_0,D_a]\neq0$. Suppose that ${\cal H}_1$ is a single-particle perturbation that acts differently on the two subsystems, ${\cal H}_1=h_a^{g}T_a^{g}+h_a^{e}T_a^{e}$, with real, time-independent coefficients $h_a^{g}$ and $h_a^{e}$. For particles with $N$ internal states, this form is fully general up to a constant, since the SU($N$) generators and the identity span all Hermitian $N\times N$ matrices. Introducing the average and differential couplings, $\bar h_a=(h_a^{g}+h_a^{e})/2$ and $\Delta h_a=(h_a^{g}-h_a^{e})/2$, we write ${\cal H}_1=\bar h_a Q_a+\Delta h_a D_a$. In the example below, the average and differential couplings commute, so we work in the frame rotating with the average coupling and set $\bar h_a=0$. Using $[T_a,T_b]=if_{abc}T_c$ and the fact that generators of different subsystems commute, $[T_a^{g},T_b^{e}]=0$, the equations of motion then read
\begin{align}
\dot Q_a&=f_{acb}\Delta h_cD_b,\label{heisenberg1}\\
\dot D_a&=f_{acb}\Delta h_cQ_b+i[{\cal H}_0,D_a].\label{heisenberg2}
\end{align}
Collecting the components into vectors $\bm Q$ and $\bm D$, and defining the antisymmetric matrix $\tOmega$ with elements $\Omega_{ab}=f_{acb}\Delta h_c$, we obtain
\begin{align}
\dot{\bm Q}&=\tOmega\bm D\label{QD}\\
\dot{\bm D}&=\tOmega\bm Q+i[{\cal H}_0,\bm D]\label{DQ}
\end{align}
Without the differential coupling, $\tOmega=0$, the charges are constant in time. They may fluctuate from one realization of the system to the next, but their noise lies entirely at $\omega=0$. With $\tOmega\neq0$, the rate of change of the charges is set by the differences, whose evolution is governed by ${\cal H}_0$ through Eq.~\eqref{DQ}. 

{\it SU(3) symmetry} We now focus on SU(3), realized by particles with three internal states, $|1\rangle$, $|2\rangle$, and $|3\rangle$, whose strong interaction is invariant under any common unitary transformation of these states. The relevant algebra is set by the operators that the strong interaction conserves. Alkali-metal atoms, for example, have $2(2I+1)$ internal states, but spin-exchange collisions conserve only the total electronic and nuclear spins, which generate two SU(2) algebras. The generators of SU(3) are the eight Hermitian, traceless $3\times3$ matrices $T_a$, the Gell-Mann matrices divided by two~\cite{GellMann_1962}. Their meaning parallels that of the Pauli matrices, where $\sigma_z$ encodes population difference, while $\sigma_x$ and $\sigma_y$ encode coherence. For SU(3), the two diagonal generators, $T_3=(|1\rangle\langle1|-|2\rangle\langle2|)/2$ and $T_8=(|1\rangle\langle1|+|2\rangle\langle2|-2|3\rangle\langle3|)/(2\sqrt3)$, describe the two independent population differences. The remaining six come in three pairs, $(|i\rangle\langle j|+|j\rangle\langle i|)/2$ and $-i(|i\rangle\langle j|-|j\rangle\langle i|)/2$, which describe the real and imaginary parts of the coherence between $|i\rangle$ and $|j\rangle$, for $(ij)=(12),(13),(23)$.

In the following, we label the internal states by the single-particle basis that diagonalizes $\Delta h_aT_a=\sum_i\varepsilon_i|i\rangle\langle i|$, common to both subsystems, and define $\Delta_{ij}=\varepsilon_i-\varepsilon_j$. Within each channel $(ij)$, the differential coupling rotates the charges into the differences and back at the rate $\Delta_{ij}$, so that, in the component order $(1,2,4,5,6,7,3,8)$, $\tOmega=\operatorname{diag}(\Delta_{12}J,\Delta_{13}J,\Delta_{23}J,0_{2\times2})$ with $J=\bigl(\begin{smallmatrix}0&-1\\1&0\end{smallmatrix}\bigr)$ (End Matter). The diagonal generators $T_3$ and $T_8$ commute with the perturbation, so the collective population differences are conserved and their noise lies at $\omega=0$. SU(2) has a single coherence channel, whereas SU(3) has three, linked by $\Delta_{13}=\Delta_{12}+\Delta_{23}$, a relation that will reappear in the stochastic line widths. To determine their noise spectra, we must now specify how the strong interaction drives the differences in Eq.~\eqref{DQ}.

{\it Coherent exchange} For two particles trapped in a lattice site, we take ${\cal H}_0=-V_{\rm ex}{\cal P}$, with $V_{\rm ex}>0$, where ${\cal P}|i,j\rangle=|j,i\rangle$ interchanges their internal states and $|i,j\rangle=|i\rangle^g|j\rangle^e$. Interchange leaves the charges unchanged, ${\cal P}Q_a{\cal P}=Q_a$, but reverses the differences, ${\cal P}D_a{\cal P}=-D_a$. Consequently, $i[{\cal H}_0,D_a]=-2iV_{\rm ex}{\cal P}D_a$, and Eq. \eqref{DQ} becomes $\dot{\bm D}=\tOmega\bm Q-2iV_{\rm ex}{\cal P}\bm D$.

\begin{figure*}[t]
\includegraphics[width=16.5cm]{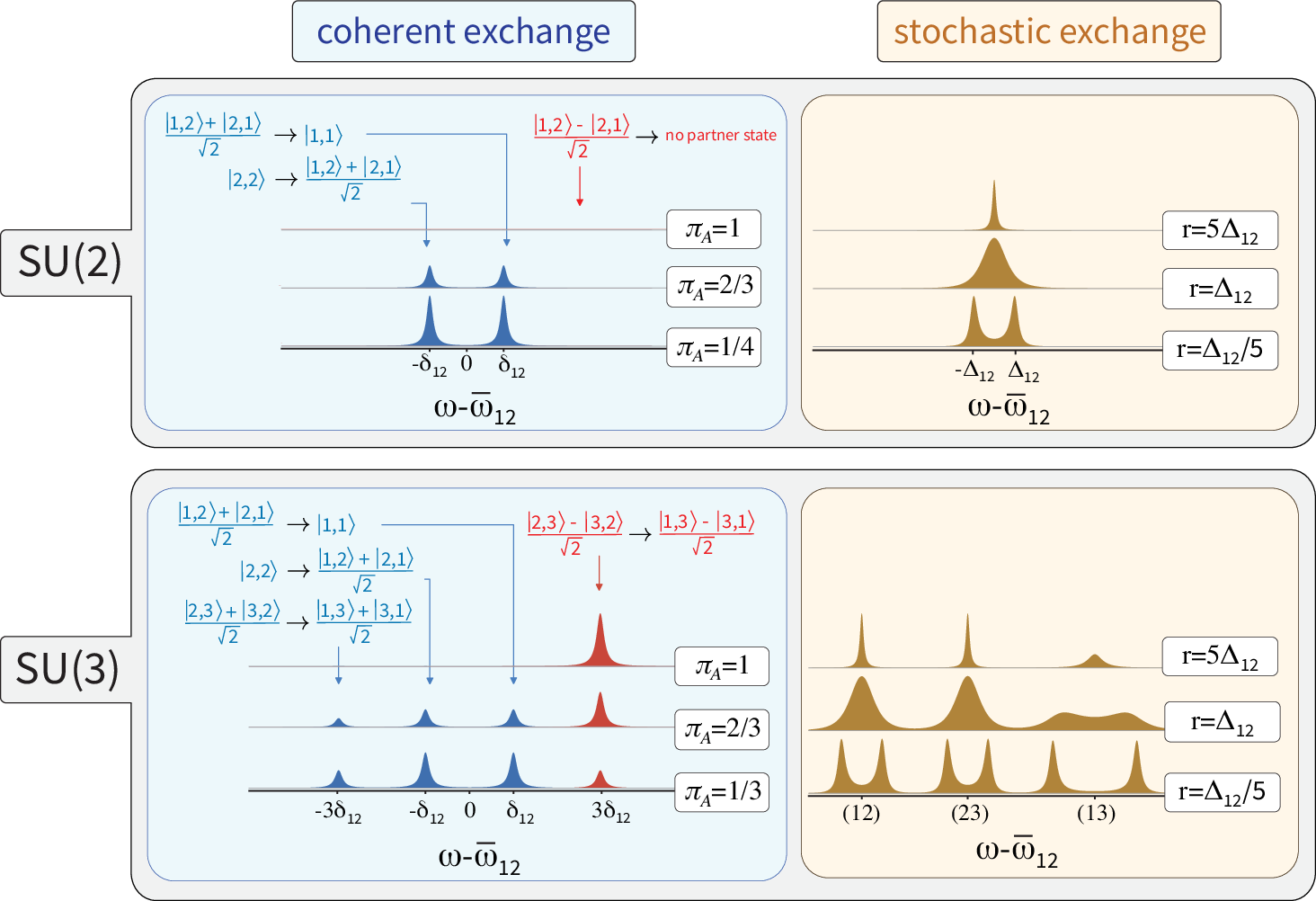}
\caption{Noise spectra (arb.\ units) under coherent (left) and stochastic (right) exchange, for SU(2) with spin-$1/2$ constituents (top) and SU(3) (bottom). Horizontal axes show frequency offsets from $\bar\omega_{12}>0$, with internal states labeled in order of decreasing common energy. \textit{Coherent exchange.} The two left panels show the spectral density $\mathsf S_{11}(\omega)$ of the collective generator $Q_1=T_1^g+T_1^e$ in channel $(12)$, with $T_1=(|1\rangle\langle2|+|2\rangle\langle1|)/2$. We choose three different values for the antisymmetric fraction $\pi_A$, starting from ndependent, maximally mixed atoms ($1/4$ for SU(2), $1/3$ for SU(3)). Offsets are expressed in units of $\delta_{12}=\Delta_{12}^2/(2V_{\rm ex})$. Blue and red identify the symmetric and antisymmetric branches; each transition label indicates one atom changing from state $2$ to state $1$. The SU(2) singlet has no collective-spin transition within its branch. For SU(3) with $\Delta_{12}=\Delta_{23}$, the outer lines lie approximately at $\pm3\delta_{12}$. For populations uniform within each sector, the antisymmetric-to-symmetric outer-line weight ratio is about $2\pi_A/(1-\pi_A)$. Positions and weights follow from the exact site Hamiltonian with the End Matter couplings; widths are chosen for display only. \textit{Stochastic exchange.} Spectra of the stochastic model (End Matter) for uncorrelated, maximally mixed subsystems, with the exchange rate $r$ increasing from bottom to top. The SU(2) panel shows channel $(12)$; the SU(3) panel sums all three channels at distinct common precession frequencies, illustrating a generic three-level system. Widths follow from the exchange dynamics, and each trace is normalized to its maximum. Slow exchange resolves two peaks at offsets $\pm\Delta_{ij}$ from each channel center; rapid exchange produces a single narrowed peak, as in spin-exchange-relaxation-free magnetometers. No separate lines identify symmetric and antisymmetric pairs.}
\label{fig:lines}
\end{figure*}

The exchange term suggests working in a basis that diagonalizes ${\cal P}$. For $i\ne j$, its eigenstates are $\ket{S_{ij}}=(|i,j\rangle+|j,i\rangle)/\sqrt2$ and $\ket{A_{ij}}=(|i,j\rangle-|j,i\rangle)/\sqrt2$, with energies $-V_{\rm ex}$ and $+V_{\rm ex}$, respectively. The charges act within these sectors, whereas the differences connect them. Under ${\cal H}_0$ alone, the differences therefore oscillate at the splitting $2V_{\rm ex}$, while the charges remain constant. Writing the differential perturbation as ${\cal D}\equiv\Delta h_aD_a$, we have ${\cal D}|i,j\rangle=\Delta_{ij}|i,j\rangle$ and ${\cal D}|j,i\rangle=-\Delta_{ij}|j,i\rangle$, so that ${\cal D}\ket{S_{ij}}=\Delta_{ij}\ket{A_{ij}}$ and ${\cal D}\ket{A_{ij}}=\Delta_{ij}\ket{S_{ij}}$. In the basis $(\ket{S_{ij}},\ket{A_{ij}})$, the full rotating-frame Hamiltonian thus has the block $h_{ij}=\begin{pmatrix}-V_{\rm ex} & \Delta_{ij}\\\Delta_{ij} & V_{\rm ex}\end{pmatrix}$, with exact eigenvalues $\pm\sqrt{V_{\rm ex}^2+\Delta_{ij}^2}$. For $|\Delta_{ij}|\ll V_{\rm ex}$, the eigenstates remain predominantly symmetric or antisymmetric. Their weak mixing gives the differences small matrix elements within each branch. Substituting these into $\dot{\bm Q}=\tOmega\bm D$ gives slow charge dynamics generated by ${\cal H}_{S/A}^{\rm eff}=\mp {\cal D}^2/(2V_{\rm ex})$, restricted to the corresponding branch (End Matter). Since ${\cal D}^2$ has eigenvalue $\Delta_{ij}^2$ on both $\ket{S_{ij}}$ and $\ket{A_{ij}}$, their energies shift by $-\Delta_{ij}^2/(2V_{\rm ex})$ and $+\Delta_{ij}^2/(2V_{\rm ex})$, respectively. The states $|i,i\rangle$ satisfy ${\cal D}|i,i\rangle=0$ and remain unshifted. The opposite level shifts make pair symmetry visible in the noise: the same internal transition contributes at different frequencies for symmetric and antisymmetric pairs (Fig.~\ref{fig:lines}).

{\it Ytterbium} In the ground state $g={}^{1}S_0$ and the metastable state $e={}^{3}P_0$ of Yb, the electronic angular momentum vanishes and the nuclear spin $I$ decouples from the electrons, so that interactions possess an SU($N$) symmetry with $N=2I+1$~\cite{Gorshkov_2010,Cazalilla_2014}. We focus on $^{173}$Yb, with $I=5/2$ and an approximate SU(6) symmetry~\cite{Taie_2012}. In this isotope, SU($N$)-symmetric interorbital spin exchange has been observed spectroscopically~\cite{Scazza_2014,Cappellini_2014}, and antiferromagnetic SU($N$) correlations have been detected in optical lattices~\cite{Ozawa_2018,Taie_2022}. With optical pumping we can restrict the gas to three nuclear-spin states, $m=1/2,3/2,5/2$, thus realizing SU(3) \cite{Pagano_2014,Cappellini_2014}. 

We consider lattice sites that each hold one \(g\) and one \(e\) atom, with nuclear-spin generators $T_a^g$ and $T_a^e$. Such pairs are prepared by exciting one atom of doubly occupied $gg$ sites on the clock transition~\cite{Scazza_2014,Cappellini_2014,Cappellini_2015} (End Matter). The interorbital interaction is then a coherent, SU($N$)-symmetric exchange, and the site Hamiltonian reads
\beq
{\cal H}_{\rm site}=-V_{\rm ex}{\cal P}+\bar h_a Q_a+\Delta h_aD_a,
\label{eq:site}
\eeq
where ${\cal P}$ exchanges the nuclear-spin states of the $g$ and $e$ atoms, and $V_{\rm ex}>0$, since the channel with antisymmetric nuclear spins is strongly repulsive~\cite{Cappellini_2014,Cappellini_2015}. On each site, $Q_a=T_a^g+T_a^e$ and $D_a=T_a^g-T_a^e$. The term $\bar h$ is the common nuclear Zeeman interaction, to which we add a weak tensor light shift, proportional to $m^2$, so that the channels $(12)$ and $(23)$, which would otherwise precess at the same frequency, are resolved. The differential coupling is supplied by the difference between the nuclear $g$-factors of the two orbitals, which arises from hyperfine mixing in $^3P_0$. Both couplings are diagonal in the nuclear basis, so $\tOmega$ has the SU(3) block structure derived above. The noise reflects the uncertainty of the collective charges in the quantum state: their variances set the total spectral weight, while their coherent evolution under ${\cal H}_0+{\cal H}_1$ produces the spectral lines without any stochastic driving. Different sites evolve independently, so that the collective spectrum is the number of sites times the single-site spectrum.

{\it What the noise reveals} The noise of the conserved charges measures precisely what conservation seems to hide: (i) correlations between the two atoms that no single-atom observable can detect, and (ii) the exchange interaction that conserves the charges. The correlations between the $g$ and $e$ atoms are captured by the population of the antisymmetric sector, $\pi_A=(1-\langle{\cal P}\rangle)/2$. Since ${\cal P}=1/3+2T_a^gT_a^e$ for SU(3), $\pi_A$ quantifies the SU(3) spin--spin correlation, $\langle T_a^gT_a^e\rangle=1/3-\pi_A$, the generalization of $\langle\bm s_1\cdot\bm s_2\rangle$ for spin-$1/2$ particles. This is a purely two-body property: in a balanced sample, with the three nuclear-spin states equally populated, each atom alone is maximally mixed whatever the value of $\pi_A$. Uncorrelated atoms populate all nine pair states equally, so that $\pi_A$ equals the fraction of antisymmetric states, $\pi_A=1/3$. Larger values signal anticorrelations. Since $\pi_A>1/2$ means $\langle{\cal P}\rangle<0$, whereas every product state $|\psi,\phi\rangle$ gives $\langle\psi,\phi|{\cal P}|\psi,\phi\rangle=|\langle\psi|\phi\rangle|^2\ge0$, and hence so does every mixture of product states, values $\pi_A>1/2$ certify nuclear spin entanglement.

The outer lines of Fig.~\ref{fig:lines} come from one atom changing from $|2\rangle$ to $|1\rangle$ while the other remains in $|3\rangle$, that is, from $\ket{S_{23}}\to\ket{S_{13}}$ in the symmetric sector and $\ket{A_{23}}\to\ket{A_{13}}$ in the antisymmetric sector. The weight of each line is proportional to the population of the pair states involved. If the population of each sector is spread evenly over its states, six symmetric and three antisymmetric, each antisymmetric state holds $\pi_A/3$ and each symmetric one $(1-\pi_A)/6$. For detection of the total charges, the detection efficiency is common to both lines and cancels, so that their weight ratio is $2\pi_A/(1-\pi_A)$. A readout of one subsystem alone, as in the proposed detection, changes only the prefactor, which follows from the site Hamiltonian (End Matter). Uniform populations within each sector follow if the prepared pair ensemble is invariant under common SU(3) rotations. Under this assumption, the relative line weights give $\pi_A$ without absolute calibration. For an illustrative pair of resolved lines at $\pi_A=2/3$, photon shot noise gives an estimated statistical uncertainty $\delta\pi_A\simeq0.05$ using $2000$ independently prepared records (End Matter).

{\it Stochastic exchange} Finally, to mimic spin-exchange collisions in hot vapors, we consider random interchanges of the internal states of $g$ and $e$ at rate $r$, each conserving $\bm Q$ and reversing $\bm D$~\cite{Anderson_1954,Kubo_1954}. Beyond alkali vapors, this description suggests possible applications to probing collisional spin dynamics and protecting multilevel collective coherence in two-orbital Yb and Sr gases~\cite{Scazza_2014,Zhang_2014}. For slow exchange, $r\ll|\Delta_{ij}|$, each channel shows two peaks near the uncoupled precession offsets $\pm\Delta_{ij}$ (Fig.~\ref{fig:lines}). Rapid exchange, $r\gg|\Delta_{ij}|$, averages the differential perturbation and produces a peak at the common precession frequency, with half width $\Gamma_{ij}\simeq\Delta_{ij}^2/(2r)$ (End Matter). Faster exchange therefore prolongs the lifetime of the collective coherences, extending the principle of spin-exchange-relaxation-free dynamics~\cite{Happer_1977,Romalis_2002,Kominis_2003} to SU($N$). Random, instantaneous swaps give symmetric and antisymmetric pairs no energy splitting, so the differential perturbation cannot shift them apart, and no separate lines identify the two pair symmetries. 

{\it Outlook} An immediate application of the coherent Yb scheme is to measure nuclear-spin correlations between neighboring lattice sites. To the extent that merging the sites preserves the joint spin state~\cite{Trotzky_2010,Greif_2013}, the noise spectrum of the resulting $g$--$e$ pair gives access to the original nearest-neighbor correlation~\cite{Ozawa_2018,Taie_2022}. More broadly, an axion-like dark-matter field could couple with different strengths to two spin species, suggesting a connection to comagnetometer searches~\cite{Graham_2013,Budker_2014,Safronova_2018,Rigoulet_2026,Kornack_2005}. In nuclei, the Coulomb interaction acts on protons and breaks the approximate isospin symmetry of the strong interaction~\cite{Miller_1990,Auerbach_1983}. The resulting transverse isospin response could reveal how this symmetry breaking couples to internal nuclear dynamics.

The work was supported by the National Natural Science Foundation of China (Grant No. W2631052).

\bibliographystyle{apsrev}
\bibliography{references}
\section*{End Matter}

\medskip
\noindent{\bf Channel structure of $\tOmega$} With $E=|1\rangle\langle2|$, $T_1=(E+E^\dagger)/2$ and $T_2=-i(E-E^\dagger)/2$, the relation $[\Delta h_aT_a,E]=\Delta_{12}E$ gives $i[\Delta h_aT_a,T_1]=-\Delta_{12}T_2$ and $i[\Delta h_aT_a,T_2]=\Delta_{12}T_1$. Since ${\cal D}$ acts with opposite signs on $g$ and $e$, it maps $(Q_1,Q_2)$ onto $\Delta_{12}J(D_1,D_2)$ and $(D_1,D_2)$ onto $\Delta_{12}J(Q_1,Q_2)$, so that channel $(12)$ contributes the same block to Eqs.~\eqref{QD} and \eqref{DQ}. Channels $(13)$ and $(23)$ follow likewise.

\medskip
\noindent{\bf Coherent charge dynamics} Let $\Pi_{S,A}=(\mathbb 1\pm{\cal P})/2$ project onto the symmetric and antisymmetric sectors, and let $\ket{s}$ and $\ket{a}$ denote unperturbed pair states in these sectors, with energies $-V_{\rm ex}$ and $+V_{\rm ex}$. Since the differential perturbation ${\cal D}=\Delta h_aD_a$ connects opposite sectors, which are separated by $2V_{\rm ex}$, first-order perturbation theory gives the weakly mixed states $\ket{\widetilde s}\simeq\ket{s}-{\cal D}\ket{s}/2V_{\rm ex}$ and $\ket{\widetilde a}\simeq\ket{a}+{\cal D}\ket{a}/2V_{\rm ex}$. The differences $D_a$ also connect opposite sectors and so have no matrix elements within an unperturbed sector. Between two perturbed states of the same sector, however, they acquire matrix elements of first order, $\langle\widetilde s'|D_a|\widetilde s\rangle\simeq-\langle s'|\{{\cal D},D_a\}|s\rangle/2V_{\rm ex}$, with the opposite sign for antisymmetric states. Within each sector, the differences therefore act as
\beq
D_{a,S/A}^{\rm eff}\simeq\mp\frac{\Pi_{S/A}\{{\cal D},D_a\}\Pi_{S/A}}{2V_{\rm ex}}.
\eeq
The charges, by contrast, act within each sector already, and their first-order corrections vanish, so they act as $Q_{a,S/A}=\Pi_{S/A}Q_a\Pi_{S/A}$. To express the charge dynamics through a Hamiltonian, note that $i[{\cal D},Q_a]=\Omega_{ab}D_b$ implies $i[{\cal D}^2,Q_a]={\cal D}\,i[{\cal D},Q_a]+i[{\cal D},Q_a]\,{\cal D}=\Omega_{ab}\{{\cal D},D_b\}$. Hence $\dot Q_{a,S/A}\simeq\Omega_{ab}D_{b,S/A}^{\rm eff}=i[{\cal H}_{S/A}^{\rm eff},Q_{a,S/A}]$, with
\beq
{\cal H}_{S/A}^{\rm eff}=\mp\frac{\Pi_{S/A}{\cal D}^2\Pi_{S/A}}{2V_{\rm ex}},
\eeq
up to the constants $\mp V_{\rm ex}$. The weak mixing thus gives the differences a response of order $\Delta_{ij}/V_{\rm ex}$, which feeds back through $\tOmega$ into charge dynamics of order $\Delta_{ij}^2/V_{\rm ex}$.

\medskip
\noindent{\bf Line positions and weights} We use $\hbar=1$ and diagonalize the laboratory-frame site Hamiltonian, whose common precession adds $\bar\omega_{ij}=\bar\varepsilon_i-\bar\varepsilon_j$ to each channel, with $\bar\varepsilon_i$ the eigenvalues of $\bar h_aT_a$. Coherences between the two exchange branches oscillate near $2V_{\rm ex}$ and average out over a record, so the spectrum follows from the populations $p_n=\langle n|\rho_0|n\rangle$ of the exact eigenstates. For a detected operator ${\cal O}$, a transition with $E_k>E_n$ contributes a positive-frequency line at $E_k-E_n$ with weight $(p_n+p_k)|\langle k|{\cal O}|n\rangle|^2/2$, for the spectral measure $d\omega/(2\pi)$. The figure uses ${\cal O}=Q_1$ and display widths.

\medskip
\noindent{\bf Pair states} We take $\rho_0=(1-\pi_A)\Pi_S/6+\pi_A\Pi_A/3$, uniform within each sector, for which $\pi_A>1/2$ is necessary and sufficient for entanglement~\cite{Werner_1989}. States with $\pi_A\simeq1$ follow from doubly occupied $gg$ sites, whose nuclear spins the Pauli principle makes antisymmetric, by exciting one atom to $e$ with a clock pulse that resolves the exchange splitting and addresses the upper branch~\cite{Cappellini_2015}.

\medskip
\noindent{\bf Parameters for $^{173}$Yb} Optical pumping restricts the atoms to $m=1/2,3/2,5/2$~\cite{Pagano_2014}. The antisymmetric pair state lies above the symmetric one, with $2V_{\rm ex}=2\pi\times13.9$~kHz at a lattice depth of $30.8$ recoil energies~\cite{Scazza_2014,Cappellini_2014,Cappellini_2015}. Both Zeeman shifts increase with $m$, the $e$-state shift exceeding the $g$-state shift of $207$~Hz/G per unit $m$ by about $111$~Hz/G~\cite{Livi_2017,Riegger_2019}. At $15$~G, including the overlap $F\simeq0.77$ of the motional wave functions of the two exchange sectors~\cite{Cappellini_2014} and labeling $|1\rangle=|5/2\rangle$, this gives $\Delta_{12}=\Delta_{23}\simeq-2\pi\times0.64$~kHz and $\delta_{12}\simeq30$~Hz. A tensor light shift $2\pi\times250~{\rm Hz}\,m^2$, identical for both orbitals, separates adjacent channel centers by $0.5$~kHz. We assume line half-widths of $20$~Hz.

\medskip
\noindent{\bf Detection and sensitivity} A weak probe in an optical cavity, detuned from the $556$-nm intercombination line, records the nuclear-spin noise of the $g$ atoms through a spin-dependent phase shift, as in cavity readout of $^{171}$Yb~\cite{Braverman_2019,PedrozoPenafiel_2020}. The probed spin component connects adjacent $m$ states and thus detects channels $(12)$ and $(23)$; lines involving the empty $m=-1/2$ state are moved away by the tensor shift. The outer lines of channel $(12)$, $\ket{A_{23}}\leftrightarrow\ket{A_{13}}$ and $\ket{S_{23}}\leftrightarrow\ket{S_{13}}$, each come from a single sector, so their weight ratio $R$ is proportional to $\pi_A/(1-\pi_A)$. The prefactor, $2$ for the total charges, becomes $\simeq1.1$ for this $g$-only readout and follows exactly from the site Hamiltonian. Channel $(23)$ gives an independent estimate of $\pi_A$.

We limit the probe to about $0.2$ scattered photons per atom in an $80$-ms record, $\Gamma_{\rm sc}\approx2.5$~s$^{-1}$. With roughly half of the scattering events changing the spin, the spin-change rate of about $1$~s$^{-1}$ stays well below the line width. A Lorentzian line of half-width $\gamma$ and positive-frequency area $w$ per pair rises above shot noise by $2\Gamma_{\rm m}w/\gamma$, where the measurement rate $\Gamma_{\rm m}=d\,\eta\,\Gamma_{\rm sc}$ is set by the effective cavity optical depth $d$ and the spin-dependent phase shift per scattered photon $\eta$. For $d=500$, $\eta=0.3$ and $\gamma=2\pi\times20$~Hz, this gives about $6w$. At $\pi_A=2/3$ the two outer lines have $w\approx0.05$ and $0.02$, including $|\langle5/2|I_+|3/2\rangle|^2=5$, and rise to about $0.3$ and $0.15$ of the shot-noise level. Each spectral point of a single record scatters by its own mean, so averaging $2000$ records determines the two peaks to about $10\%$ and $20\%$ and their ratio to about $20\%$, giving $\delta\pi_A=\pi_A(1-\pi_A)\,\delta R/R\simeq0.05$ in about $3$~minutes.

\medskip
\noindent{\bf Stochastic exchange} Each random exchange conserves $\bm Q$ and reverses $\bm D$, so exchanges at rate $r$ replace $i[{\cal H}_0,\bm D]$ in Eq.~\eqref{DQ} by $-2r\bm D+\bm\xi$, with $\bm\xi$ a stochastic force. Differentiating Eq.~\eqref{QD} then gives
\beq
\ddot{\bm Q}=-\tK\bm Q-2r\dot{\bm Q}+\tOmega\bm\xi,
\label{eq:oscillator}
\eeq
i.e. $Q_a$ are damped oscillators driven by exchange noise, where $\tK=\tOmega\tOmega^T$ has eigenvalues $\Delta_{ij}^2$ on the coherence channels. For a maximally mixed state, $\langle\xi_a(t)\xi_b(t')\rangle=\Xi\delta_{ab}\delta(t-t')$ with $\Xi=4rv$, where $v$ is the common variance of $Q_a$ and $D_a$, and each channel has the spectrum $\mathsf S_{(ij)}(\omega)=\Xi\Delta_{ij}^2/[(\Delta_{ij}^2-\omega^2)^2+4r^2\omega^2]$ about $\bar\omega_{ij}$. For $r\gg|\Delta_{ij}|$ the peak has half width $\Gamma_{ij}\simeq\Delta_{ij}^2/(2r)$. For SU(3) with $\varepsilon_2$ between $\varepsilon_1$ and $\varepsilon_3$, $|\Delta_{13}|=|\Delta_{12}|+|\Delta_{23}|$ then implies $\sqrt{\Gamma_{13}}\simeq\sqrt{\Gamma_{12}}+\sqrt{\Gamma_{23}}$, independently of $r$.
\end{document}